\documentclass[12pt]{article}
\usepackage[utf8]{inputenc}
\usepackage[british]{babel}
\usepackage{cmap}
\usepackage{lmodern}
\usepackage[T1]{fontenc}

\usepackage{amssymb, amsmath, amsthm}
\usepackage[a4paper,top=25mm,bottom=25mm,left=25mm,right=25mm]{geometry}
\usepackage{ragged2e}

\usepackage{authblk} % for headings
\usepackage{pifont}
\usepackage{graphicx}
\usepackage[dvipsnames,svgnames,table]{xcolor}
\usepackage[figuresright]{rotating}
\usepackage{xtab} % tackle the long tables
\usepackage{longtable} % tackle the long tables
\usepackage{multirow}
\usepackage{footnote}
\usepackage[stable]{footmisc}
\usepackage{chngpage} % allows for temporary adjustment of side margins
\usepackage{pdflscape} % landscape environment
\usepackage{tocbibind} % includes everything in ToC

\usepackage{pgfplots}
\pgfplotsset{compat=1.18}
\pgfplotsset{every tick label/.append style={font=\footnotesize}}
\usepackage{setspace}
\makesavenoteenv{tabular}
\usepackage{tabularx}
\usepackage{booktabs}
\usepackage{threeparttable} % [flushleft]
\usepackage[referable]{threeparttablex} % footnotes in tabu
\newcolumntype{R}{>{\raggedleft\arraybackslash}X}
\newcolumntype{L}{>{\raggedright\arraybackslash}X}
\newcolumntype{C}{>{\centering\arraybackslash}X}
\newcolumntype{A}{>{\columncolor{gray!25}}C}
\newcolumntype{a}{>{\columncolor{gray!25}}c}

\newlength{\tablen}

\usepackage{dcolumn} % alignment to decimal points
\newcolumntype{.}{D{.}{.}{-1}}

\usepackage{tikz}
\usetikzlibrary{arrows, calc, matrix, patterns, positioning, trees}
\usepackage[semicolon]{natbib}
\usepackage[hyphens]{url}
\usepackage{hyperref} % [hidelinks]
\hypersetup{
  colorlinks   = true,    		% Colours links instead of ugly boxes
  urlcolor     = blue,    		% Colour for external hyperlinks
  linkcolor    = blue,			% Colour of internal links
  citecolor    = ForestGreen,		  	% Colour of citations
}
\usepackage{microtype}
\usepackage[justification=centering]{caption} % [justification=centering]

\usepackage[labelformat=simple]{subcaption}

\DeclareCaptionLabelFormat{parenthesis}{(#2)}
\makeatletter
\renewcommand\p@subfigure{\arabic{figure}.}
\makeatother

\DeclareCaptionLabelFormat{parenthesis}{(#2)}
\makeatletter
\renewcommand\p@subtable{\arabic{table}.}
\makeatother

\usepackage{alphalph}

\def\addlegendimage{\csname pgfplots@addlegendimage\endcsname}

\usepackage{enumitem}

\setlist[itemize]{leftmargin=2.5\parindent}
\setlist[enumerate]{leftmargin=2.5\parindent}

\theoremstyle{plain}
\theoremstyle{definition}

\theoremstyle{remark}

\def\keywords{\vspace{.5em} % Add keywords
{\noindent \textit{Keywords}: }}

\def\AMS{\vspace{.5em} % Add keywords
{\noindent \textbf{\emph{MSC} class}: }}

\def\JEL{\vspace{.5em} % Add keywords
{\noindent \textbf{\emph{JEL} classification number}: }}

\title{When momentum beats skill: Penalty \\ shootouts in UEFA club competitions}
\author{
\href{https://sites.google.com/view/laszlocsato}{L\'aszl\'o Csat\'o}\thanks{~Corresponding author \newline
E-mail: \emph{laszlo.csato@sztaki.hun-ren.hu} \newline
Institute for Computer Science and Control (SZTAKI), Hungarian Research Network (HUN-REN), Laboratory on Engineering and Management Intelligence, Research Group of Operations Research and Decision Systems, Budapest, Hungary \newline % Hungary, 1111 Budapest, Kende street 13-17.
Corvinus University of Budapest (BCE), Institute of Operations and Decision Sciences, Department of Operations Research and Actuarial Sciences, Budapest, Hungary}
$\qquad \qquad$
R\'obert R\'acz\thanks{~E-mail: \emph{raczr2002@gmail.com} \newline
Budapest University of Technology and Economics, Budapest, Hungary}
}
\date{\today}

\def\Dedication{
{\noindent
``\emph{The outcome of penalty shoot-outs is often referred to as a ``lottery'', suggesting that luck, rather than the skill level of the player, predetermines outcome success.}''\footnote{~Source: \citet[Abstract]{WoodJordetWilson2015}.}
}}

\begin{document}

\newgeometry{top=25mm,bottom=25mm,left=25mm,right=25mm}
\maketitle
\thispagestyle{empty}
\Dedication

\begin{abstract}
\noindent
In contrast to consistent results in the literature, a recent study found that stronger football teams, identified by Elo ratings, are no more likely to win a penalty shootout than their weaker opponents. Using an extended sample from European international club competitions, our paper tests the robustness of this unexpected result by considering alternative measures of strength: the UEFA club coefficient and the market value of the goalkeeper. Furthermore, psychological momentum is quantified based on the exact time of the last goal. We find that, while stronger teams do not win with a higher probability, scoring the last goal towards the end of the match may provide some advantage. Consequently, future studies on penalty shootouts should control for the time of the last goal.
\end{abstract}


\AMS{62P20, 90B90}
% Applications of statistics to economics
% Case-oriented studies in operations research

\JEL{C42, D79, Z20}
% Forecasting and Prediction Methods + Simulation Methods
% Analysis of Collective Decision-Making; Other
% Sports Economics; General

\clearpage
%\restoregeometry

\section{Introduction} \label{Sec1}

A unique natural experiment exists in sports where the subjects are professionals who have to perform a simple task: football penalty shootouts. Penalty shootouts are used as a final tie-breaking rule in knockout tournaments to determine the winner for decades. Unsurprisingly, this setting has received serious attention in both empirical and theoretical economics \citep{AzarBar-Eli2023} since the pioneering study of \cite{ApesteguiaPalacios-Huerta2010}.

Our paper contributes to the literature on predicting success in penalty shootouts by focusing on two factors.
The first is the role of team strength. \citet{ArrondelDuhautoisLaslier2019} and \citet{Krumer2020b} find that clubs from a higher division have a higher probability of winning a penalty shootout in national cups. Stronger teams identified by betting odds \citep{WunderlichBergeMemmertRein2020, Pipke2025} and the market values of the players \citep{vanHemertvanderKamp2026} are also significantly more likely to win, though the advantage appears moderate.
In contrast, higher Football Club Elo Ratings do not provide a significant advantage in club competitions organised by the Union of European Football Associations (UEFA) and their qualifiers \citep{CsatoPetroczy2026}. We join the controversy by checking the robustness of this unexpected result to alternative measures of team strength. In particular, our paper considers UEFA club coefficients and the market value of goalkeepers.
While UEFA club coefficients are known to be inferior to Elo rating in predicting match outcomes, as the club coefficient does not account for domestic performance \citep{Csato2024c}, teams with more international experience may perform better in penalty shootouts, where psychological pressure is a more important issue than during the match. The skills of the goalkeeper can also be crucial to winning a penalty shootout due to their involvement in all penalties kicked by the opposing team. Indeed, goalkeeper market value has a significant positive impact on winning in a sample of 409 shootouts \citep[Appendix~III]{vanHemertvanderKamp2026}. Analogously, players miss the goal significantly more often against goalkeepers with higher market value, even though the probability of saving a penalty shot on target is basically identical for all goalkeepers \citep{BrinkschulteWunderlichFurleyMemmert2023}.

The second dimension addressed by us is psychological momentum. According to \citet{Krumer2021b}, an additional goal scored by the away team in regular time significantly increases the chance of winning the penalty shootout, but this effect is insignificant for the home team. Other studies do not find evidence for the impact of scoring the last goal \citep{CsatoPetroczy2026, vanHemertvanderKamp2026} or more goals \citep{CsatoPetroczy2026}.
Our innovation here resides in considering the exact \emph{time} of the last goal. This might be crucial because the psychological shock suffered from a late last goal, almost at the end of regular or extra time, is probably higher compared to a shock from an early last goal.

Our results based on all (292) penalty shootouts in UEFA club competitions from 2000/01 to 2026 show that neither a higher UEFA club coefficient nor a more valuable goalkeeper provides a significant advantage for the stronger (or weaker) team. However, a function of remaining time after the last goal is mildly significant in some model specifications: teams scoring the last goal, which is ``responsible'' for reaching the penalty shootout, towards the end of the match are more likely to win.

The study is structured as follows.
Section~\ref{Sec2} describes the data and details the methods used in the statistical analysis. The results are presented in Section~\ref{Sec3} and discussed in Section~\ref{Sec4}.

\section{Data and methodology} \label{Sec2}

\begin{table}[t!]
  \centering
  \caption{Penalty shootouts in UEFA club competitions from the 2000/01 season to 2026}
  \label{Table1}
\centerline{
\begin{threeparttable}
    \rowcolors{1}{}{gray!20}
    \begin{tabularx}{1.05\textwidth}{lCCCc} \toprule
          & Champions League & Europa League & Conference League & Total \\ \bottomrule
    Qualification & 44 (22) & 105 (33) & 79 (79) & 228 (134) \\
    Knockout stage & 14 (5) & 29 (11) & 9 (9) & 52 (25) \\
    Final & 7 (1) & 5 (3) & 0 (0) & 12 (4) \\ \toprule
    Total & 65 (28) & 139 (47) & 88 (88) & 292 (163) \\ \bottomrule
    \end{tabularx}
\begin{tablenotes} \footnotesize
\item
\emph{Notes}:
The UEFA Conference League was called UEFA Europa Conference League until the 2023/24 season.
\item
Knockout stage contains the knockout stage without the final, since the final is played on a neutral field in contrast to the standard two-legged matches.
\item
Numbers in parenthesis show the matches played from the 2020/21 season to 2026.
\end{tablenotes}
\end{threeparttable}
}
\end{table}

The data of all penalty shootouts in UEFA club competitions and their qualifiers are collected from the beginning of the 2000/01 season until the end of 2026. Thus, only the qualification matches are included from the 2026/27 season. Compared to the sample of \citet{CsatoPetroczy2026}, the 24 shootouts played in 2026 are added.
Table~\ref{Table1} shows the distribution across the three tournaments and their stages.
%In contrast to the usual two-legged knockout stage matches, the final is only one match played at a neutral venue.

The final dataset consists of 292 matches decided by a penalty shootout with the following details:
(1) the day of the match;
(2) the round of the match in the tournament;
(3) the names of both clubs;
(4) the location of the match;
(5) the number of goals scored by both clubs;
(6) the club scoring the last goal in regular or extra time;
(7) the time of the last goal (minute);
(8) the club kicking the first penalty (first-mover);
(10) the UEFA club coefficients of both clubs;
(9) the Transfermarkt (\url{https://www.transfermarkt.com/}) market value of the goalkeeper who defended in the penalty shootout for both clubs.
One goalkeeper was substituted in 11 matches, including five where this happened just before the penalty shootout.
%; naturally, the goalkeeper who defended during the shootout are considered in all these cases.

Missing data occur for two reasons.
43 matches ended in a goalless draw, when the last goal and its time are non-existent.
The value of at least one goalkeeper is not announced by Transfermarkt in 46 matches, which excludes computing the relative market value.

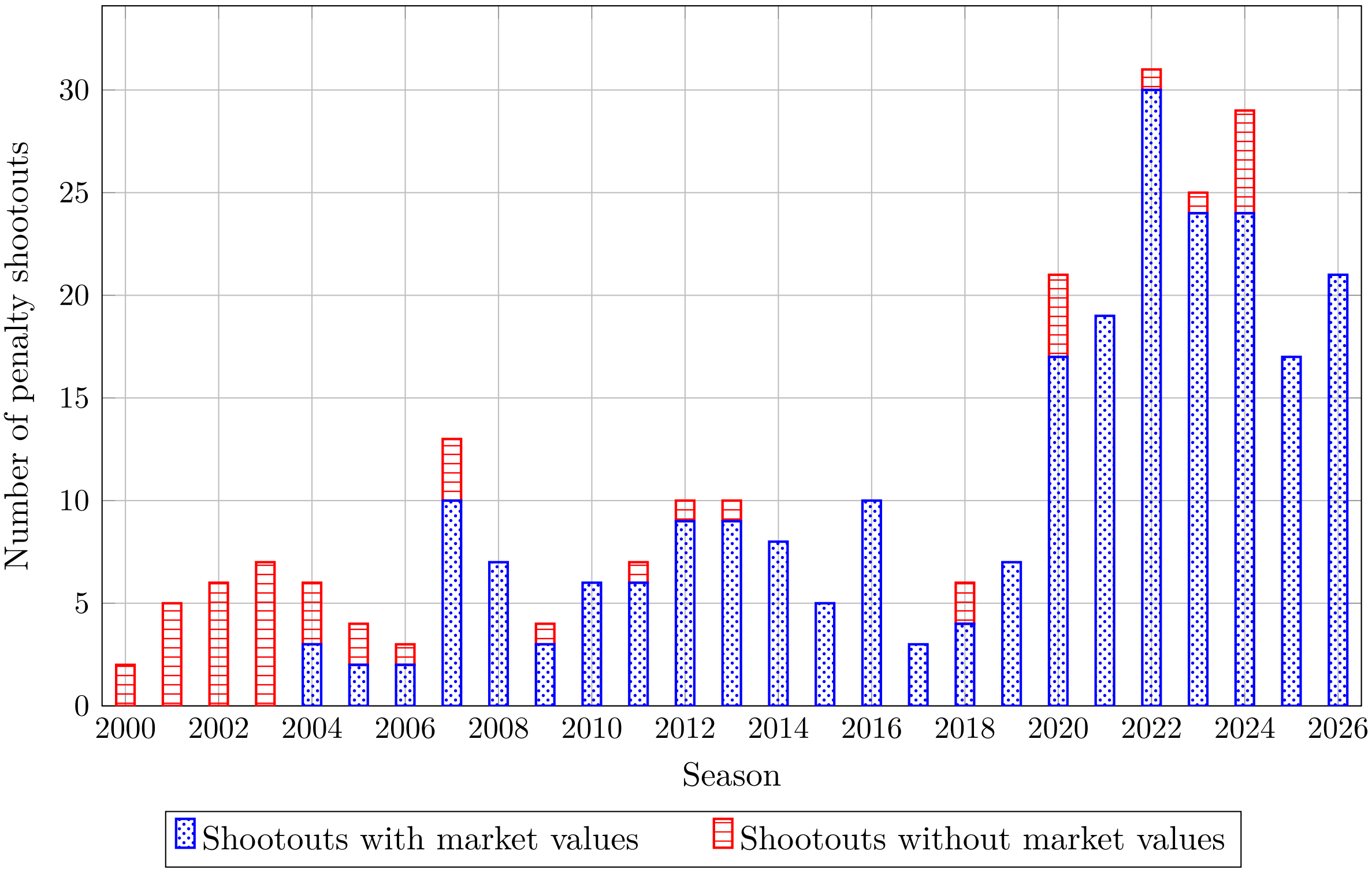
\begin{figure}[t!]
\centering

\begin{tikzpicture}
%\selectcolormodel{gray}
\begin{axis}[
width = \textwidth, 
height = 0.6\textwidth,
xmajorgrids,
ymajorgrids,
%xbar stacked,
%bar width = 10pt,
xlabel = {Season},
xlabel style = {align=center, font=\small},
x tick label style={/pgf/number format/.cd,set thousands separator={}},
ylabel = {Number of penalty shootouts},
ylabel style = {align=center, font=\small},
xmin = 1999.5,
xmax = 2026.5,
ybar stacked,
bar width = 6pt,
ymin = 0,
legend style = {font=\small,at={(0.05,-0.15)},anchor=north west,legend columns=2},
legend entries = {Shootouts with market values$\qquad$, Shootouts without market values},
]
% With market values
\addplot [blue, thick, pattern = crosshatch dots, pattern color = blue] coordinates{
(2000,0)
(2001,0)
(2002,0)
(2003,0)
(2004,3)
(2005,2)
(2006,2)
(2007,10)
(2008,7)
(2009,3)
(2010,6)
(2011,6)
(2012,9)
(2013,9)
(2014,8)
(2015,5)
(2016,10)
(2017,3)
(2018,4)
(2019,7)
(2020,17)
(2021,19)
(2022,30)
(2023,24)
(2024,24)
(2025,17)
(2026,21)
};
% Without market values
\addplot [red, thick, pattern = horizontal lines, pattern color = red] coordinates{
(2000,2)
(2001,5)
(2002,6)
(2003,7)
(2004,3)
(2005,2)
(2006,1)
(2007,3)
(2008,0)
(2009,1)
(2010,0)
(2011,1)
(2012,1)
(2013,1)
(2014,0)
(2015,0)
(2016,0)
(2017,0)
(2018,2)
(2019,0)
(2020,4)
(2021,0)
(2022,1)
(2023,1)
(2024,5)
(2025,0)
(2026,0)
};
\end{axis}
\end{tikzpicture}

\captionsetup{justification=centerfirst}
\caption{Number of penalty shootouts in UEFA club competitions in each season \\ \vspace{0.2cm}
\footnotesize{\emph{Note}: Seasons are identified by the year when they started.}}
\label{Fig1}
\end{figure}

%\end{document}

The number of penalty shootouts by season can be seen in Figure~\ref{Fig1}, together with the availability of goalkeeper market values. A substantial growth arises from the 2020/21 season, when the majority of qualifying matches were played in one leg due to the Covid-19 pandemic. The away goals rule was scrapped in the 2021/22 season, which mechanically increased the probability of penalty shootouts, by about ten percentage points from 5\% to 15\% in balanced ties \citep{ForrestKosciolekTena2025}. Finally, the third competition, the UEFA (Europa) Conference League, also started in 2021/22. Hence, more than half (55.8\%) of all penalty shootouts occurred in the last seven seasons (Table~\ref{Table1}).

Matches without goalkeeper market value data are excluded from the relevant analyses. The missing values usually appear in the matches played earlier (Figure~\ref{Fig1}) or by weaker teams. For example, the value remains unknown only for the Faroese team K\'I Klaksvik in both the 2022/23 and 2023/24 seasons.
However, it is reasonable to assume that the dynamics of penalty shootouts are not influenced by the availability of market values.

17 matches were played on a neutral field: 11 finals, four matches played by a Belarusian team and two matches played by an Israeli team. Matches played behind closed doors or in another stadium are counted as a home match for the team playing in its home country. For the 2011/12 UEFA Champions League final, played in M\"unchen, Bayern M\"unchen is considered the home team.

Standard statistical methods are used to analyse winning in penalty shootouts.
First, two-sided binomial tests are conducted. The numbers of wins and losses are computed for three definitions of relative team strength and the time of the last goal.

Second, we estimate logistic regressions in the following form:
\[
\log \left( \frac{p_i}{1-p_i} \right) = \beta_0 + \beta_1 \mathit{SD}_i + \beta_2 \mathit{LG}_i + \beta_3 F_i + \beta_4 K_i +  \beta_5 \mathit{GD}_i,
\]
where $p_i$ is the (unobserved) winning probability of team A. The approach of \citet{Krumer2021b} and \citet{vanHemertvanderKamp2026} is adopted; the dependent variable equals 0 (1) if the randomly assigned team A loses (wins) the penalty shootout.
The covariates are match location ($F_i = 1$ if team A plays at home, $F_i = -1$ if team A plays away, $F_i = 0$ if the match is played on a neutral field), shooting order ($K_i = 1$ if team A kicks the first penalty in each round, $K_i = -1$ if team A kicks the second penalty in each round), and goal difference ($\mathit{GD}_i$ equals the number of goals scored by team A minus the number of goals scored by team B in both regular and extra time).

The two independent variables reflect relative skills ($\mathit{SD}_i$) and psychological momentum ($\mathit{LG}_i$).
For strength difference $\mathit{SD}_i$, we consider three alternative definitions:
\begin{enumerate}
\item
$\mathit{SD}_i^{(1)}$ is the UEFA club coefficient of team A minus the club coefficient of team B;
\item
$\mathit{SD}_i^{(2)}$ is the UEFA club coefficient of team A divided by the sum of club coefficients of teams A and B;
\item
$\mathit{SD}_i^{(3)}$ is the goalkeeper market value of team A divided by the sum of goalkeeper market values of teams A and B.
\end{enumerate}
$\mathit{SD}_i^{(3)}$ coincides with the definition of \citet{vanHemertvanderKamp2026}, the only previous study using market value as a measure of team strength in penalty shootouts.

\begin{figure}[t!]
\centering

\begin{subfigure}{\textwidth}
\centering
\caption{Distribution of club coefficient difference $\mathit{SD}_i^{(1)}$}
\label{Fig2a}

\begin{tikzpicture}
%\selectcolormodel{gray}
\begin{axis}[
width = \textwidth, 
height = 0.5\textwidth,
xmajorgrids,
ymajorgrids,
%xbar stacked,
%bar width = 10pt,
xlabel = {Home team UEFA club coefficient minus away team UEFA club coefficient},
xlabel style = {align=center, font=\small},
symbolic x coords = {$\mathit{SD}_i^{(1)} < -50$,$-50 \leq \mathit{SD}_i^{(1)} < -35$,$-35 \leq \mathit{SD}_i^{(1)} < -25$,$-25 \leq \mathit{SD}_i^{(1)} < -15$,$-15 \leq \mathit{SD}_i^{(1)} < -5$,$-5 \leq \mathit{SD}_i^{(1)} < 0$,$0 \leq \mathit{SD}_i^{(1)} < 5$,$5 \leq \mathit{SD}_i^{(1)} < 15$,$15 \leq \mathit{SD}_i^{(1)} < 25$,$25 \leq \mathit{SD}_i^{(1)} < 35$,$35 \leq \mathit{SD}_i^{(1)} < 50$,$50 \leq \mathit{SD}_i^{(1)}$},
xtick=data,
enlarge x limits = 0.05,
x tick label style = {rotate=90},
ybar,
bar width = 10pt,
ymin = 0,
%ymode = log,
scaled y ticks = false,
yticklabel style = {/pgf/number format/fixed,/pgf/number format/precision=5},
ylabel = {Number of penalty shootouts},
ylabel style = {align=center, font=\small},
]
% Official seeding
\addplot [blue, thick, pattern = crosshatch dots, pattern color = blue] coordinates{
($\mathit{SD}_i^{(1)} < -50$,4)
($-50 \leq \mathit{SD}_i^{(1)} < -35$,15)
($-35 \leq \mathit{SD}_i^{(1)} < -25$,16)
($-25 \leq \mathit{SD}_i^{(1)} < -15$,17)
($-15 \leq \mathit{SD}_i^{(1)} < -5$,49)
($-5 \leq \mathit{SD}_i^{(1)} < 0$,54)
($0 \leq \mathit{SD}_i^{(1)} < 5$,48)
($5 \leq \mathit{SD}_i^{(1)} < 15$,32)
($15 \leq \mathit{SD}_i^{(1)} < 25$,23)
($25 \leq \mathit{SD}_i^{(1)} < 35$,22)
($35 \leq \mathit{SD}_i^{(1)} < 50$,7)
($50 \leq \mathit{SD}_i^{(1)}$,5)
};
\end{axis}
\end{tikzpicture}
\end{subfigure}

\vspace{0.25cm}
\begin{subfigure}{\textwidth}
\centering
\caption{Distribution of club coefficient share $\mathit{SD}_i^{(2)}$}
\label{Fig2b}

\begin{tikzpicture}
%\selectcolormodel{gray}
\begin{axis}[
width = \textwidth, 
height = 0.5\textwidth,
xmajorgrids,
ymajorgrids,
%xbar stacked,
%bar width = 10pt,
xlabel = {Home team UEFA club coefficient divided by the sum of UEFA club coefficients},
xlabel style = {align=center, font=\small},
symbolic x coords = {0--0.05,0.05--0.1,0.1--0.15,0.15--0.2,0.2--0.25,0.25--0.3,0.3--0.35,0.35--0.4,0.4--0.45,0.45--0.5,0.5--0.55,0.55--0.6,0.6--0.65,0.65--0.7,0.7--0.75,0.75--0.8,0.8--0.85,0.85--0.9,0.9--0.95,0.95--1},
xtick=data,
enlarge x limits = 0.02,
x tick label style = {rotate=90},
ybar,
bar width = 8pt,
ymin = 0,
%ymode = log,
scaled y ticks = false,
yticklabel style = {/pgf/number format/fixed,/pgf/number format/precision=5},
ylabel = {Number of penalty shootouts},
ylabel style = {align=center, font=\small},
]
% Official seeding
\addplot [blue, thick, pattern = crosshatch dots, pattern color = blue] coordinates{
(0--0.05,1)
(0.05--0.1,7)
(0.1--0.15,15)
(0.15--0.2,17)
(0.2--0.25,24)
(0.25--0.3,23)
(0.3--0.35,28)
(0.35--0.4,17)
(0.4--0.45,9)
(0.45--0.5,12)
(0.5--0.55,16)
(0.55--0.6,19)
(0.6--0.65,18)
(0.65--0.7,19)
(0.7--0.75,22)
(0.75--0.8,16)
(0.8--0.85,11)
(0.85--0.9,14)
(0.9--0.95,4)
(0.95--1,0)
};

\coordinate (A) at (axis cs:{[normalized]9.5},\pgfkeysvalueof{/pgfplots/ymin});
\coordinate (B) at (axis cs:{[normalized]9.5},\pgfkeysvalueof{/pgfplots/ymax});

\draw [black,very thick] (A) -- (B);
\end{axis}
\end{tikzpicture}
\end{subfigure}

\caption{Distribution of relative UEFA club coefficients}
\label{Fig2}

\end{figure}

%\end{document}

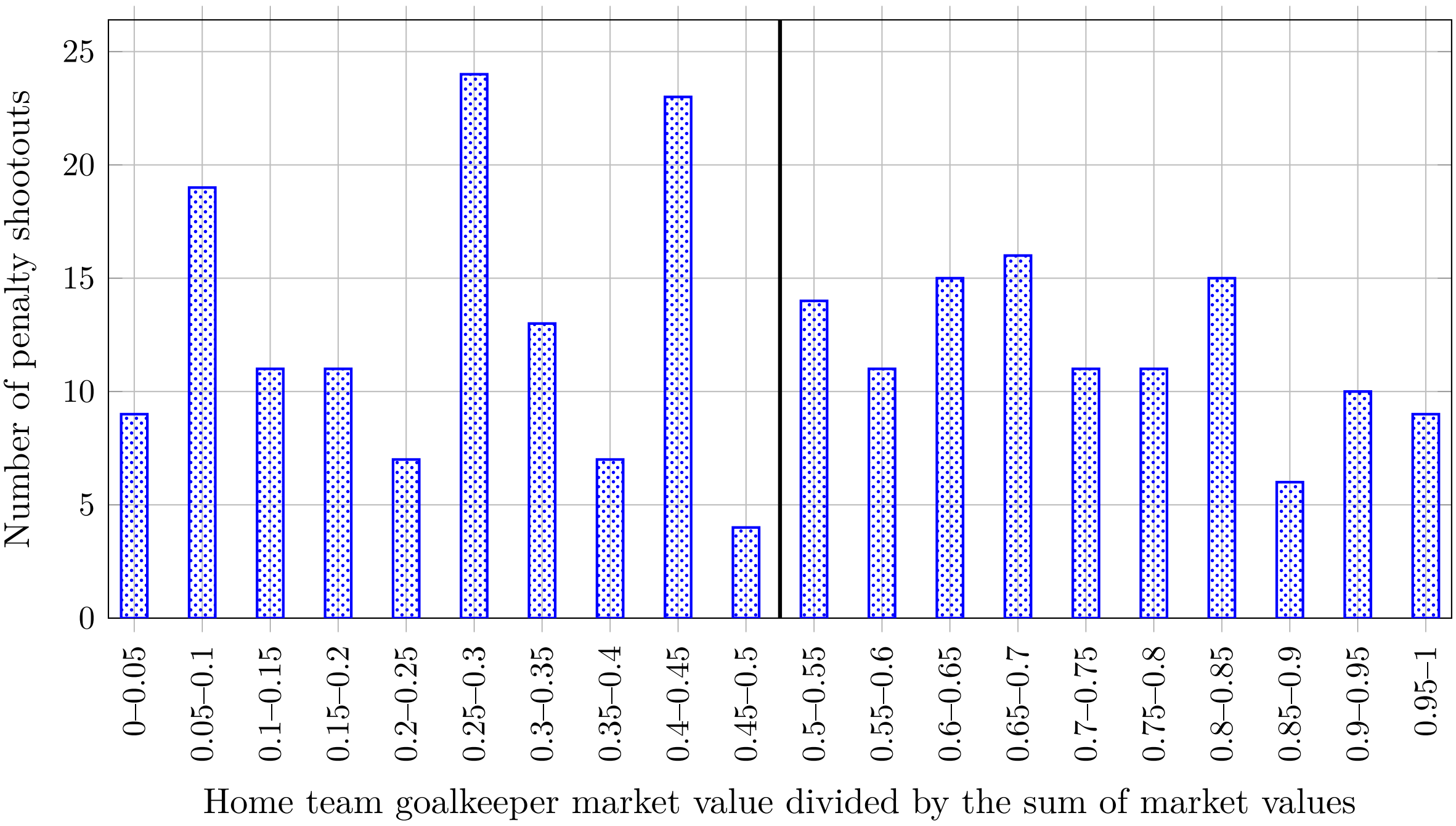
\begin{figure}[t!]
\centering

\begin{tikzpicture}
%\selectcolormodel{gray}
\begin{axis}[
width = \textwidth, 
height = 0.5\textwidth,
xmajorgrids,
ymajorgrids,
%xbar stacked,
%bar width = 10pt,
xlabel = {Home team goalkeeper market value divided by the sum of market values},
xlabel style = {align=center, font=\small},
symbolic x coords = {0--0.05,0.05--0.1,0.1--0.15,0.15--0.2,0.2--0.25,0.25--0.3,0.3--0.35,0.35--0.4,0.4--0.45,0.45--0.5,0.5--0.55,0.55--0.6,0.6--0.65,0.65--0.7,0.7--0.75,0.75--0.8,0.8--0.85,0.85--0.9,0.9--0.95,0.95--1},
xtick=data,
enlarge x limits = 0.02,
x tick label style = {rotate=90},
ybar,
bar width = 8pt,
ymin = 0,
%ymode = log,
scaled y ticks = false,
yticklabel style = {/pgf/number format/fixed,/pgf/number format/precision=5},
ylabel = {Number of penalty shootouts},
ylabel style = {align=center, font=\small},
]
% Official seeding
\addplot [blue, thick, pattern = crosshatch dots, pattern color = blue] coordinates{
(0--0.05,9)
(0.05--0.1,19)
(0.1--0.15,11)
(0.15--0.2,11)
(0.2--0.25,7)
(0.25--0.3,24)
(0.3--0.35,13)
(0.35--0.4,7)
(0.4--0.45,23)
(0.45--0.5,4)
(0.5--0.55,14)
(0.55--0.6,11)
(0.6--0.65,15)
(0.65--0.7,16)
(0.7--0.75,11)
(0.75--0.8,11)
(0.8--0.85,15)
(0.85--0.9,6)
(0.9--0.95,10)
(0.95--1,9)
};

\coordinate (A) at (axis cs:{[normalized]9.5},\pgfkeysvalueof{/pgfplots/ymin});
\coordinate (B) at (axis cs:{[normalized]9.5},\pgfkeysvalueof{/pgfplots/ymax});

\draw [black,very thick] (A) -- (B);
\end{axis}
\end{tikzpicture}

\caption{Distribution of goalkeeper market value share $\mathit{SD}_i^{(3)}$}
\label{Fig3}

\end{figure}

%\end{document}

Figures~\ref{Fig2} and \ref{Fig3} show the histograms of strength differences based on UEFA club coefficients ($\mathit{SD}_i^{(1)}$ and $\mathit{SD}_i^{(2)}$) and goalkeeper market values ($\mathit{SD}_i^{(3)}$), respectively. Even though the condition that the matches are decided by a penalty shootout suggests some similarity between the two teams, the data are quite heterogeneous, especially regarding market values when the shares are not far from a uniform distribution. 

Let $1 \leq t \leq 120$ denote the time of the last goal. We consider two main specifications for the last goal variable $\mathit{LG}_i$ as follows.
\[
\mathit{LG}_i^{(1)} = \begin{cases}
\sqrt{1 / \left( 130 - t \right)} \textcolor{white}{-0} \qquad \text{if team A scored the last goal}, \\
-\sqrt{1 / \left( 130 - t \right)} \textcolor{white}{0} \qquad \text{if team B scored the last goal}, \\
0\textcolor{white}{\sqrt{1 / \left( 121 - t \right)}} \textcolor{white}{-} \qquad \text{if the match ended in a goalless draw}.
\end{cases}
\]
According to the first metric $\mathit{LG}_i^{(1)}$, a goal scored 1 (5) minutes before the end of the match is twice as valuable as a goal scored 34 (50) minutes before the end.

However, this definition does not reflect that a goal scored at the end of regular time may have a higher effect, as it leads to extra time and, finally, penalty shootouts, compared to a goal scored at the beginning of extra time. This is addressed by the second measure.
\[
\mathit{LG}_i^{(2)} = \begin{cases}
\sqrt{1 / \left( 130 - t \right)} \textcolor{white}{-0} \qquad \text{if team A scored the last goal in extra time ($t \geq 91$)}, \\
-\sqrt{1 / \left( 130 - t \right)} \textcolor{white}{0} \qquad \text{if team B scored the last goal in extra time ($t \geq 91$)}, \\
\sqrt{1 / \left( 100 - t \right)} \textcolor{white}{-0} \qquad \text{if team A scored the last goal in regular time ($t \leq 90$)}, \\
-\sqrt{1 / \left( 100 - t \right)} \textcolor{white}{0} \qquad \text{if team B scored the last goal in regular time ($t \leq 90$)}, \\
0\textcolor{white}{\sqrt{1 / \left( 121 - t \right)}} \textcolor{white}{-} \qquad \text{if the match ended in a goalless draw}.
\end{cases}
\]

As a robustness check, three further definitions are used.
$\mathit{LG}_i^{(3)}$ and $\mathit{LG}_i^{(4)}$ coincide with $\mathit{LG}_i^{(1)}$ and $\mathit{LG}_i^{(2)}$, respectively, but they do not take the square root.
Finally, $\mathit{LG}_i^{(5)}$ equals $+1$ ($-1$) if team A (team B) scored the last goal, and 0 if the match ended in a goalless draw.

\input{Figure4_last_goal_distribution}

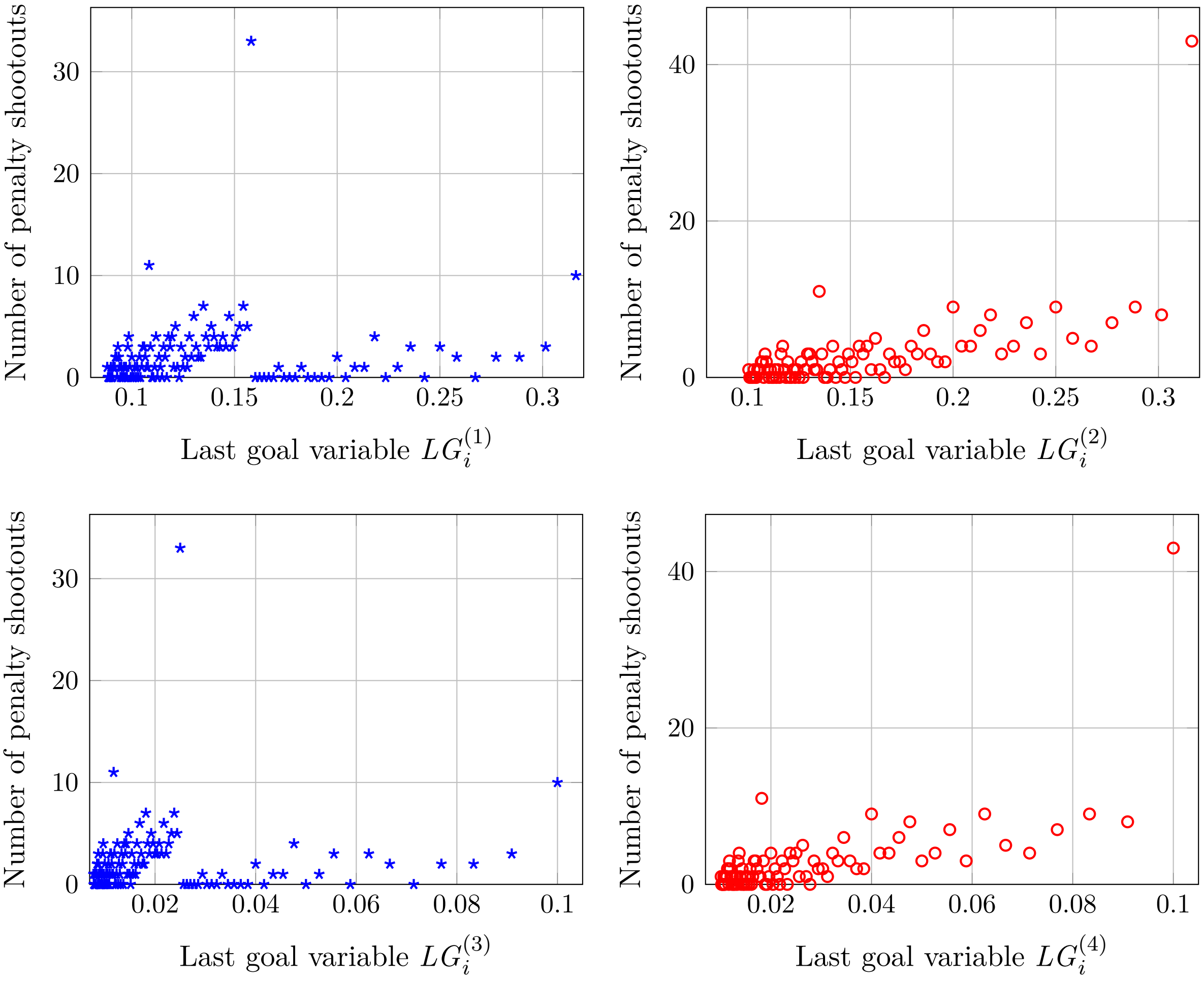
Figure~\ref{Fig4} presents the distributions of the last goal variables $\mathit{LG}_i^{(1)}$--$\mathit{LG}_i^{(4)}$. As expected, the last goal is usually scored towards the end of the match; in particular, 33 and 10 last goals are scored in the last minute of regular time and extra time (including injury time in both cases), respectively.

\section{Results} \label{Sec3}

\begin{figure}[t!]
\centering

\begin{subfigure}{\textwidth}
\centering
\caption{Club coefficient difference}
\label{Fig5a}

\begin{tikzpicture}
%\selectcolormodel{gray}
\begin{axis}[
width = \textwidth, 
height = 0.6\textwidth,
xmajorgrids,
ymajorgrids,
%xbar stacked,
%bar width = 10pt,
%xlabel = {Weighted average of points in the FIFA World Ranking},
%xlabel style = {align=center, font=\small},
symbolic x coords = {Club coeff diff $> 0$,Club coeff diff $> 5$,Club coeff diff $> 10$,Club coeff diff $> 15$,Club coeff diff $> 25$},
xtick = data,
xticklabel style = {rotate=15, anchor=north, xshift=-15pt, yshift=-10pt},
ylabel = {Winning probability (\%)},
ylabel style = {align=center, font=\small},
ymin = 36,
ymax = 64,
ybar,
bar width = 20pt,
yticklabel style = {/pgf/number format/fixed,/pgf/number format/precision=5},
]
% Wiinning probability
\addplot [blue, thick, pattern = crosshatch dots, pattern color = blue] coordinates{
(Club coeff diff $> 0$,49.3103448275862)
(Club coeff diff $> 5$,51.063829787234)
(Club coeff diff $> 10$,53.6764705882353)
(Club coeff diff $> 15$,56.4814814814815)
(Club coeff diff $> 25$,57.9710144927536)
};

% Club coeff diff > 0, 0
\coordinate (A) at (axis cs:{[normalized]-0.3},44.09859871);
\coordinate (B) at (axis cs:{[normalized]+0.3},44.09859871);
\coordinate (C) at (axis cs:{[normalized]-0.3},55.90140129);
\coordinate (D) at (axis cs:{[normalized]+0.3},55.90140129);

\draw [black,very thick,dashed] (A) -- (B);
\draw [black,very thick,dashed] (C) -- (D);

% Club coeff diff > 5, 1
\coordinate (A) at (axis cs:{[normalized]0.7},42.63667354);
\coordinate (B) at (axis cs:{[normalized]1.3},42.63667354);
\coordinate (C) at (axis cs:{[normalized]0.7},57.36332646);
\coordinate (D) at (axis cs:{[normalized]1.3},57.36332646);

\draw [black,very thick,dashed] (A) -- (B);
\draw [black,very thick,dashed] (C) -- (D);

% Club coeff diff > 10, 2
\coordinate (A) at (axis cs:{[normalized]1.7},41.3111686);
\coordinate (B) at (axis cs:{[normalized]2.3},41.3111686);
\coordinate (C) at (axis cs:{[normalized]1.7},58.6888314);
\coordinate (D) at (axis cs:{[normalized]2.3},58.6888314);

\draw [black,very thick,dashed] (A) -- (B);
\draw [black,very thick,dashed] (C) -- (D);

% Club coeff diff > 15, 3
\coordinate (A) at (axis cs:{[normalized]2.7},40.22430085);
\coordinate (B) at (axis cs:{[normalized]3.3},40.22430085);
\coordinate (C) at (axis cs:{[normalized]2.7},59.77569915);
\coordinate (D) at (axis cs:{[normalized]3.3},59.77569915);

\draw [black,very thick,dashed] (A) -- (B);
\draw [black,very thick,dashed] (C) -- (D);

% Club coeff diff > 25, 4
\coordinate (A) at (axis cs:{[normalized]3.7},37.62035809);
\coordinate (B) at (axis cs:{[normalized]4.3},37.62035809);
\coordinate (C) at (axis cs:{[normalized]3.7},62.37964191);
\coordinate (D) at (axis cs:{[normalized]4.3},62.37964191);

\draw [black,very thick,dashed] (A) -- (B);
\draw [black,very thick,dashed] (C) -- (D);

\draw [black,very thick] ({rel axis cs:0,0} |- {axis cs:Club coeff diff $> 0$,50}) -- ({axis cs:Club coeff diff $> 25$,50} -| {rel axis cs:1,0});

\end{axis}
\end{tikzpicture}
\end{subfigure}

\vspace{0.25cm}
\begin{subfigure}{\textwidth}
\centering
\caption{Club coefficient ratio}
\label{Fig5b}

\begin{tikzpicture}
%\selectcolormodel{gray}
\begin{axis}[
width = \textwidth, 
height = 0.6\textwidth,
xmajorgrids,
ymajorgrids,
%xbar stacked,
%bar width = 10pt,
%xlabel = {Weighted average of points in the FIFA World Ranking},
%xlabel style = {align=center, font=\small},
symbolic x coords = {Club coeff ratio $> 1$,Club coeff ratio $> 1.5$,Club coeff ratio $> 2$,Club coeff ratio $> 3$,Club coeff ratio $> 4$},
xtick = data,
xticklabel style = {rotate=15, anchor=north, xshift=-15pt, yshift=-10pt},
ylabel = {Winning probability (\%)},
ylabel style = {align=center, font=\small},
ymin = 36,
ymax = 64,
ybar,
bar width = 20pt,
yticklabel style = {/pgf/number format/fixed,/pgf/number format/precision=5},
]
% Wiinning probability
\addplot [blue, thick, pattern = crosshatch dots, pattern color = blue] coordinates{
(Club coeff ratio $> 1$,49.3103448275862)
(Club coeff ratio $> 1.5$,51.6949152542373)
(Club coeff ratio $> 2$,50)
(Club coeff ratio $> 3$,48.6238532110092)
(Club coeff ratio $> 4$,53.6231884057971)
};

% Club coeff ratio > 1, 0
\coordinate (A) at (axis cs:{[normalized]-0.3},44.09859871);
\coordinate (B) at (axis cs:{[normalized]+0.3},44.09859871);
\coordinate (C) at (axis cs:{[normalized]-0.3},55.90140129);
\coordinate (D) at (axis cs:{[normalized]+0.3},55.90140129);

\draw [black,very thick,dashed] (A) -- (B);
\draw [black,very thick,dashed] (C) -- (D);

% Club coeff ratio > 1.5, 1
\coordinate (A) at (axis cs:{[normalized]0.7},43.44418558);
\coordinate (B) at (axis cs:{[normalized]1.3},43.44418558);
\coordinate (C) at (axis cs:{[normalized]0.7},56.55581442);
\coordinate (D) at (axis cs:{[normalized]1.3},56.55581442);

\draw [black,very thick,dashed] (A) -- (B);
\draw [black,very thick,dashed] (C) -- (D);

% Club coeff ratio > 2, 2
\coordinate (A) at (axis cs:{[normalized]1.7},42.33960306);
\coordinate (B) at (axis cs:{[normalized]2.3},42.33960306);
\coordinate (C) at (axis cs:{[normalized]1.7},57.66039694);
\coordinate (D) at (axis cs:{[normalized]2.3},57.66039694);

\draw [black,very thick,dashed] (A) -- (B);
\draw [black,very thick,dashed] (C) -- (D);

% Club coeff ratio > 3, 3
\coordinate (A) at (axis cs:{[normalized]2.7},40.22430085);
\coordinate (B) at (axis cs:{[normalized]3.3},40.22430085);
\coordinate (C) at (axis cs:{[normalized]2.7},59.77569915);
\coordinate (D) at (axis cs:{[normalized]3.3},59.77569915);

\draw [black,very thick,dashed] (A) -- (B);
\draw [black,very thick,dashed] (C) -- (D);

% Club coeff ratio > 4, 4
\coordinate (A) at (axis cs:{[normalized]3.7},37.62035809);
\coordinate (B) at (axis cs:{[normalized]4.3},37.62035809);
\coordinate (C) at (axis cs:{[normalized]3.7},62.37964191);
\coordinate (D) at (axis cs:{[normalized]4.3},62.37964191);

\draw [black,very thick,dashed] (A) -- (B);
\draw [black,very thick,dashed] (C) -- (D);

\draw [black,very thick] ({rel axis cs:0,0} |- {axis cs:Club coeff ratio $> 1$,50}) -- ({axis cs:Club coeff ratio $> 4$,50} -| {rel axis cs:1,0});

\end{axis}
\end{tikzpicture}
\end{subfigure}

\captionsetup{justification=centerfirst}
\caption{Binomial tests: UEFA club coefficient \\ \vspace{0.2cm}
\footnotesize{\emph{Note}: The dashed lines show the bounds of the 95\% Clopper--Pearson exact confidence interval around no advantage of 50\% in a two-sided test.}}
\label{Fig5}
\end{figure}

%\end{document}

Figure~\ref{Fig5} reports the results of binomial tests that examine the impact of UEFA club coefficients; five different thresholds are considered for both the difference and ratio of club coefficients to identify the favourite team. While a higher share of UEFA club coefficients (Figure~\ref{Fig5b}) does not appear to affect the winning probability, the chance of the stronger team monotonically increases as the difference between club coefficients grows (Figure~\ref{Fig5a}). However, the $p$-values always remain above 0.21; thus, we cannot reject the null hypothesis that the outcome of a penalty shootout is random with respect to UEFA club coefficients.
%Figure~\ref{Fig2} reports only 291 matches because Chelsea and Manchester United had the same UEFA club coefficient in the 2007/08 UEFA Champions League final.

\begin{figure}[t!]
\centering

\begin{tikzpicture}
%\selectcolormodel{gray}
\begin{axis}[
width = \textwidth, 
height = 0.6\textwidth,
xmajorgrids,
ymajorgrids,
%xbar stacked,
%bar width = 10pt,
%xlabel = {Weighted average of points in the FIFA World Ranking},
%xlabel style = {align=center, font=\small},
symbolic x coords = {GK MV ratio $> 1$,GK MV ratio $> 1.5$,GK MV ratio $> 2$,GK MV ratio $> 3$,GK MV ratio $> 5$},
xtick = data,
xticklabel style = {rotate=15, anchor=north, xshift=-15pt, yshift=-10pt},
ylabel = {Winning probability (\%)},
ylabel style = {align=center, font=\small},
ymin = 36,
ymax = 64,
ybar,
bar width = 20pt,
yticklabel style = {/pgf/number format/fixed,/pgf/number format/precision=5},
]
% Wiinning probability
\addplot [blue, thick, pattern = crosshatch dots, pattern color = blue] coordinates{
(GK MV ratio $> 1$,51.8828451882845)
(GK MV ratio $> 1.5$,50.5154639175258)
(GK MV ratio $> 2$,52.2875816993464)
(GK MV ratio $> 3$,56.8627450980392)
(GK MV ratio $> 5$,58.3333333333333)
};

% GK market value > 1, 0
\coordinate (A) at (axis cs:{[normalized]-0.3},43.47237329);
\coordinate (B) at (axis cs:{[normalized]+0.3},43.47237329);
\coordinate (C) at (axis cs:{[normalized]-0.3},56.52762671);
\coordinate (D) at (axis cs:{[normalized]+0.3},56.52762671);

\draw [black,very thick,dashed] (A) -- (B);
\draw [black,very thick,dashed] (C) -- (D);

% GK market value > 1.5, 1
\coordinate (A) at (axis cs:{[normalized]0.7},42.75394164);
\coordinate (B) at (axis cs:{[normalized]1.3},42.75394164);
\coordinate (C) at (axis cs:{[normalized]0.7},57.24605836);
\coordinate (D) at (axis cs:{[normalized]1.3},57.24605836);

\draw [black,very thick,dashed] (A) -- (B);
\draw [black,very thick,dashed] (C) -- (D);

% GK market value > 2, 2
\coordinate (A) at (axis cs:{[normalized]1.7},41.79151819);
\coordinate (B) at (axis cs:{[normalized]2.3},41.79151819);
\coordinate (C) at (axis cs:{[normalized]1.7},58.20848181);
\coordinate (D) at (axis cs:{[normalized]2.3},58.20848181);

\draw [black,very thick,dashed] (A) -- (B);
\draw [black,very thick,dashed] (C) -- (D);

% GK market value > 3, 3
\coordinate (A) at (axis cs:{[normalized]2.7},39.93449352);
\coordinate (B) at (axis cs:{[normalized]3.3},39.93449352);
\coordinate (C) at (axis cs:{[normalized]2.7},60.06550648);
\coordinate (D) at (axis cs:{[normalized]3.3},60.06550648);

\draw [black,very thick,dashed] (A) -- (B);
\draw [black,very thick,dashed] (C) -- (D);

% GK market value > 5, 4
\coordinate (A) at (axis cs:{[normalized]3.7},37.97571161);
\coordinate (B) at (axis cs:{[normalized]4.3},37.97571161);
\coordinate (C) at (axis cs:{[normalized]3.7},62.02428839);
\coordinate (D) at (axis cs:{[normalized]4.3},62.02428839);

\draw [black,very thick,dashed] (A) -- (B);
\draw [black,very thick,dashed] (C) -- (D);

\draw [black,very thick] ({rel axis cs:0,0} |- {axis cs:GK MV ratio $> 1$,50}) -- ({axis cs:GK MV ratio $> 5$,50} -| {rel axis cs:1,0});

\end{axis}
\end{tikzpicture}

\captionsetup{justification=centerfirst}
\caption{Binomial tests: Goalkeeper market value \\ \vspace{0.2cm}
\footnotesize{\emph{Note}: The dashed lines show the bounds of the 95\% Clopper--Pearson exact confidence interval around no advantage of 50\% in a two-sided test.}}
\label{Fig6}
\end{figure}

%\end{document}

Figure~\ref{Fig6} repeats the same statistical test for goalkeeper market value. Analogous to Figure~\ref{Fig5a}, teams with a substantial advantage in goalkeeper market value win more than 55\% of penalty shootouts, which suggests a potential positive impact, although the null hypothesis of randomness cannot be rejected (the minimal $p$-value exceeds 0.19).

\begin{figure}[t!]
\centering

\begin{tikzpicture}
%\selectcolormodel{gray}
\begin{axis}[
width = \textwidth, 
height = 0.6\textwidth,
xmajorgrids,
ymajorgrids,
%xbar stacked,
%bar width = 10pt,
%xlabel = {Weighted average of points in the FIFA World Ranking},
%xlabel style = {align=center, font=\small},
symbolic x coords = {Last goal $\geq 1$,Last goal $\geq 46$,Last goal $\geq 75$,Last goal $\geq 90$,Last goal $\geq 106$},
xtick = data,
xticklabel style = {rotate=15, anchor=north, xshift=-15pt, yshift=-10pt},
ylabel = {Winning probability (\%)},
ylabel style = {align=center, font=\small},
ymin = 29,
ymax = 71,
ybar,
bar width = 20pt,
yticklabel style = {/pgf/number format/fixed,/pgf/number format/precision=5},
]
% Wiinning probability
\addplot [blue, thick, pattern = crosshatch dots, pattern color = blue] coordinates{
(Last goal $\geq 1$,54.6184738955823)
(Last goal $\geq 46$,56.4102564102564)
(Last goal $\geq 75$,57.037037037037)
(Last goal $\geq 90$,57.9710144927536)
(Last goal $\geq 106$,59.375)
};

% Last goal >= 1, 0
\coordinate (A) at (axis cs:{[normalized]-0.3},43.60810864);
\coordinate (B) at (axis cs:{[normalized]+0.3},43.60810864);
\coordinate (C) at (axis cs:{[normalized]-0.3},56.39189136);
\coordinate (D) at (axis cs:{[normalized]+0.3},56.39189136);

\draw [black,very thick,dashed] (A) -- (B);
\draw [black,very thick,dashed] (C) -- (D);

% Last goal >= 46, 1
\coordinate (A) at (axis cs:{[normalized]0.7},42.75394164);
\coordinate (B) at (axis cs:{[normalized]1.3},42.75394164);
\coordinate (C) at (axis cs:{[normalized]0.7},57.24605836);
\coordinate (D) at (axis cs:{[normalized]1.3},57.24605836);

\draw [black,very thick,dashed] (A) -- (B);
\draw [black,very thick,dashed] (C) -- (D);

% Last goal >= 76, 2
\coordinate (A) at (axis cs:{[normalized]1.7},41.24509816);
\coordinate (B) at (axis cs:{[normalized]2.3},41.24509816);
\coordinate (C) at (axis cs:{[normalized]1.7},58.75490184);
\coordinate (D) at (axis cs:{[normalized]2.3},58.75490184);

\draw [black,very thick,dashed] (A) -- (B);
\draw [black,very thick,dashed] (C) -- (D);

% Last goal >= 90, 3
\coordinate (A) at (axis cs:{[normalized]2.7},37.62035809);
\coordinate (B) at (axis cs:{[normalized]3.3},37.62035809);
\coordinate (C) at (axis cs:{[normalized]2.7},62.37964191);
\coordinate (D) at (axis cs:{[normalized]3.3},62.37964191);

\draw [black,very thick,dashed] (A) -- (B);
\draw [black,very thick,dashed] (C) -- (D);

% Last goal >= 106, 4
\coordinate (A) at (axis cs:{[normalized]3.7},31.88749642);
\coordinate (B) at (axis cs:{[normalized]4.3},31.88749642);
\coordinate (C) at (axis cs:{[normalized]3.7},68.11250358);
\coordinate (D) at (axis cs:{[normalized]4.3},68.11250358);

\draw [black,very thick,dashed] (A) -- (B);
\draw [black,very thick,dashed] (C) -- (D);

\draw [black,very thick] ({rel axis cs:0,0} |- {axis cs:Last goal $\geq 1$,50}) -- ({axis cs:Last goal $\geq 106$,50} -| {rel axis cs:1,0});

\end{axis}
\end{tikzpicture}

\captionsetup{justification=centerfirst}
\caption{Binomial tests: Time of the last goal (minute) \\ \vspace{0.2cm}
\footnotesize{\emph{Note}: The dashed lines show the bounds of the 95\% Clopper--Pearson exact confidence interval around no advantage of 50\% in a two-sided test.}}
\label{Fig7}
\end{figure}

%\end{document}

Figure~\ref{Fig7} shows binomial tests for the time of the last goal, which has not been studied in the previous literature. The team scoring the last goal wins consistently more than half of all penalty shootouts, and this proportion gradually increases when the last goal is scored later. A last goal in extra time implies a success rate over 60\%. However, none of these values are statistically significant at the 5\% level. Nonetheless, if the last goal is scored in the second half of the match or in extra time, the winning probability of the club scoring the last goal becomes significant at the 10\% level ($p = 0.085$).

\begin{table}[t!]
  \centering
  \caption{Logistic regression models for winning a penalty \\ shootout, baseline last goal variables $\mathit{LG}_1$ and $\mathit{LG}_2$}
  \label{Table2}
\centerline{
    \rowcolors{1}{}{gray!20}
\begin{threeparttable}
    \begin{tabularx}{1\textwidth}{ll RRR RRR} \toprule \hiderowcolors
    Model &       & M1    & M2    & M3    & M4    & M5    & M6 \\
    Strength difference & & $\mathit{SD}_i^{(1)}$ & $\mathit{SD}_i^{(2)}$ & $\mathit{SD}_i^{(3)}$ & $\mathit{SD}_i^{(1)}$ & $\mathit{SD}_i^{(2)}$ & $\mathit{SD}_i^{(3)}$ \\
    Last goal variable & & \multicolumn{3}{c}{$\mathit{LG}_1$} & \multicolumn{3}{c}{$\mathit{LG}_2$} \\ \bottomrule \showrowcolors
    Constant ($\beta_0$) & Coeff & $-$0.176 & $-$0.230 & $-$0.343 & $-$0.172 & $-$0.230 & $-$0.330 \\
          & SE    & 0.119 & 0.276 & 0.262 & 0.119 & 0.276 & 0.262 \\
          & $p$-value & 0.140 & 0.404 & 0.191 & 0.149 & 0.404 & 0.208 \\
          & Odds  & 0.839 & 0.794 & 0.710 & 0.842 & 0.794 & 0.719 \\ \hline
    Strength ($\beta_1$) & Coeff & 0.005 & 0.112 & 0.434 & 0.005 & 0.120 & 0.415 \\
          & SE    & 0.005 & 0.503 & 0.474 & 0.005 & 0.504 & 0.472 \\
          & $p$-value & 0.335 & 0.824 & 0.359 & 0.322 & 0.812 & 0.380 \\
          & Odds  & 1.005 & 1.118 & 1.544 & 1.005 & 1.127 & 1.514 \\ \hline
    Last goal ($\beta_2$) & Coeff & 1.476 & 1.455 & 1.827 & 1.018 & 0.993 & 1.194 \\
          & SE    & 0.902 & 0.902 & 0.979 & 0.650 & 0.650 & 0.716 \\
          & $p$-value & 0.102 & 0.107 & 0.062* & 0.117 & 0.127 & 0.095* \\
          & Odds  & 4.377 & 4.283 & 6.217 & 2.769 & 2.699 & 3.300 \\ \hline
    Field ($\beta_3$) & Coeff & $-$0.164 & $-$0.163 & $-$0.180 & $-$0.166 & $-$0.164 & $-$0.182 \\
          & SE    & 0.129 & 0.129 & 0.140 & 0.129 & 0.129 & 0.140 \\
          & $p$-value & 0.203 & 0.206 & 0.198 & 0.198 & 0.202 & 0.194 \\
          & Odds  & 0.849 & 0.850 & 0.835 & 0.847 & 0.848 & 0.834 \\ \hline
    First ($\beta_4$) & Coeff & 0.127 & 0.124 & 0.141 & 0.127 & 0.124 & 0.137 \\
          & SE    & 0.121 & 0.121 & 0.133 & 0.121 & 0.121 & 0.133 \\
          & $p$-value & 0.294 & 0.302 & 0.288 & 0.293 & 0.302 & 0.302 \\
          & Odds  & 1.135 & 1.133 & 1.152 & 1.135 & 1.133 & 1.147 \\ \hline
    Goal diff ($\beta_5$) & Coeff & 0.010 & 0.001 & $-$0.048 & 0.007 & 0.000 & $-$0.045 \\
          & SE    & 0.142 & 0.141 & 0.153 & 0.143 & 0.143 & 0.155 \\
          & $p$-value & 0.943 & 0.992 & 0.754 & 0.959 & 0.998 & 0.771 \\
          & Odds  & 1.010 & 1.001 & 0.953 & 1.007 & 1.000 & 0.956 \\ \hline
    Observations &       & 292   & 292   & 246   & 292   & 292   & 246 \\
    AIC   &       & 407.9 & 408.8 & 344.6 & 408.1 & 409.0 & 345.3 \\ \bottomrule
    \end{tabularx}
\begin{tablenotes} \footnotesize
\item
\emph{Notes}:
The dependent variable is 1 (0) if the randomly chosen team A wins (loses) the penalty shootout. Each column represents a separate regression.
\item
Standard errors are in parentheses. Significance: * $p < 10\%$; ** $p < 5\%$; *** $p < 1\%$.
\item
Strength difference and last goal variables are defined in Section~\ref{Sec2}.
\end{tablenotes}
\end{threeparttable}
}
\end{table}

The impact of strength difference and the time of the last goal on the probability of winning is investigated by logistic regressions, where we control for the venue, the shooting order, and the overall goal difference in the second leg.
The results for $\mathit{LG}_1$ and $\mathit{LG}_2$ are presented in Table~\ref{Table2}. All coefficients are insignificant at the 5\% level, but a last goal scored later has a significant effect at the 10\% level if team strength is measured by goalkeeper market value (models M3 and M6). If UEFA club coefficients are used for this purpose, the estimated coefficient $\beta_2$ remains positive and close to significant with a $p$-value below 0.15.

This mild evidence for the momentum effect is reinforced by the alternative specifications in Tables~\ref{Table_A1} and \ref{Table_A2} in the Appendix, based on $\mathit{LG}_3$ and $\mathit{LG}_4$, as well as the identity of the club that scored the last goal ($\mathit{LG}_5$). Again, all coefficients are insignificant at the 5\% level, but a last goal scored later has a significant effect at the 10\% level if team strength is measured by goalkeeper market value, with considering regular and extra time equivalently (model A3). The corresponding coefficients are all positive with a $p$-value below 0.15, suggesting that the insignificance is probably caused by limited sample size.

\section{Discussion} \label{Sec4}

Investigating whether stronger football teams win significantly more penalty shootouts than their weaker opponents has been a popular research topic recently. Previous studies quantified team strength by the division of the club \citep{ArrondelDuhautoisLaslier2019, Krumer2020b}, betting odds \citep{WunderlichBergeMemmertRein2020, Pipke2025}, or market value \citep{vanHemertvanderKamp2026}. They uniformly find that penalty shootouts differ from a pure coin toss and skills are positively related to success.
However, according to \citet{CsatoPetroczy2026}, penalty shootouts in UEFA club competitions do not fit into this picture when team strengths are measured by Football Club Elo Ratings: better teams win with the same probability of 50\%.

Inspired by this controversy, our work has examined the same sample from UEFA club competitions -- after including matches played in the last season -- by analysing two alternative measures of team strength: UEFA club coefficient and the market value of the goalkeeper. Club coefficients reflect performance in the last five seasons of UEFA club competitions and have never been used in existing studies. \citet{vanHemertvanderKamp2026} have already investigated the market value of the goalkeeper, but for a different sample of 409 penalty shootouts, which merges national cups, UEFA club competitions without their qualifiers, and matches of national teams.
We have also considered psychological momentum in a novel way, by taking into account the exact time of the last goal.

Regarding team strength, our results are fully in line with \citet{CsatoPetroczy2026}: skills do not matter. Consequently, they contradict previous findings that stronger teams are more likely to win a penalty shootout. \citet{CsatoPetroczy2026} provide an extensive discussion of the potential causes. The most likely explanation is the relatively homogeneous sample of clubs in UEFA club competitions. For example, even though teams with more valuable goalkeepers have a significantly higher probability of winning according to \citet{vanHemertvanderKamp2026}, two-thirds of their sample contains shootouts from national cups (276 out of 409) where the pressure on the favourite team may be weaker.
Another possible cause can be the dominance of penalty shootouts kicked in the last seven seasons, which provide the majority of our sample (see Figure~\ref{Fig1} and Table~\ref{Table1}). For instance, in contrast to earlier works \citep{ApesteguiaPalacios-Huerta2010, Palacios-Huerta2014, RudiOlivaresShatty2020}, recent studies on large samples \citep{Pipke2025, VollmerSchochBrandes2024} do not find evidence for a first-mover advantage; and the first-mover advantage indeed became less important in the Netherlands over time \citep{vanOursvanTuijl2026}. Weaker teams perhaps devote more time now to practice penalties, justified by the higher frequency of penalty shootouts after the removal of the away goals rule.

We have found mild evidence that psychological momentum, quantified through the time of the last goal, could have a significant effect on winning probabilities. This would make sense as, without the last goal, the opponent would qualify, so their players might be disappointed when they are forced to play a penalty shootout by late events. \citet{Krumer2021b} reports a similar psychological effect: scoring more goals in the second leg has a positive effect on the probability of winning the shootout, but only for the away team.

Naturally, the current study has inherent limitations.
We do not control for some variables such as supportive spectators behind the goal, although this factor is found to be insignificant by \citet{ButlerButlerSingleton2026}.
Our sample contains fewer than 300 penalty shootouts, even though it is comprehensive regarding the last two and a half decades of UEFA club competitions. The sample size could be increased mainly by waiting for the arrival of more data over time, since goalkeeper market values are essentially unavailable before 2000, as Figure~\ref{Fig1} shows.
Finally, the data come from elite European club football, and the dynamics of penalty shootouts at lower levels, in domestic cups, and in women's football may be different.

To conclude, our paper has two important messages for research on penalty shootouts.
The impact of team strength (players' skills) requires further investigation, as empirical observations remain inconclusive so far.
Even more importantly, since scoring the last goal towards the end of the match appears to be positively associated with the win of the comeback team, appropriate control variables should be included in all future studies.

\section*{Data availability statement}
\addcontentsline{toc}{section}{Data availability statement}
\noindent
The data analysed during the current study are public and available from the corresponding author on reasonable request.
%The data analysed during the current study are provided as Supplementary Material.

\section*{Acknowledgements}
\addcontentsline{toc}{section}{Acknowledgements}
\noindent
We appreciate the help of \emph{Mil\'an Kolonics} and \emph{D\'ora Gr\'eta Petr\'oczy} in data collection. \\
%We are grateful to \emph{Alex Krumer} and \emph{Fabian Wunderlich} for their useful comments. \\
%Two anonymous reviewers provided valuable remarks on earlier drafts. \\
The research was supported by the National Research, Development and Innovation Office under Grants Advanced 152220 and FK 145838, and by the J\'anos Bolyai Research Scholarship of the Hungarian Academy of Sciences.

\bibliographystyle{apalike}
\bibliography{All_references}

\clearpage
\setcounter{section}{0}
\renewcommand{\thesubsection}{A.\arabic{subsection}}

\setcounter{figure}{0}
\renewcommand{\thefigure}{A.\arabic{figure}}

\setcounter{table}{0}
\renewcommand{\thetable}{A.\arabic{table}}

\section*{Appendix}
\addcontentsline{toc}{section}{Appendix}

\begin{table}[ht!]
  \centering
  \caption{Logistic regression models for winning a penalty \\ shootout, alternative last goal variables $\mathit{LG}_3$ and $\mathit{LG}_4$}
  \label{Table_A1}
\centerline{
    \rowcolors{1}{}{gray!20}
\begin{threeparttable}
    \begin{tabularx}{1\textwidth}{ll RRR RRR} \toprule \hiderowcolors
    Model &       & A1    & A2    & A3    & A4    & A5    & A6 \\
    Strength difference & & $\mathit{SD}_i^{(1)}$ & $\mathit{SD}_i^{(2)}$ & $\mathit{SD}_i^{(3)}$ & $\mathit{SD}_i^{(1)}$ & $\mathit{SD}_i^{(2)}$ & $\mathit{SD}_i^{(3)}$ \\
    Last goal variable & & \multicolumn{3}{c}{$\mathit{LG}_3$} & \multicolumn{3}{c}{$\mathit{LG}_4$} \\ \bottomrule \showrowcolors
    Constant ($\beta_0$) & Coeff & $-$0.180 & $-$0.236 & $-$0.340 & $-$0.173 & $-$0.236 & $-$0.322 \\
          & SE    & 0.119 & 0.276 & 0.262 & 0.119 & 0.276 & 0.261 \\
          & $p$-value & 0.129 & 0.392 & 0.194 & 0.146 & 0.392 & 0.217 \\
          & Odds  & 0.835 & 0.790 & 0.711 & 0.841 & 0.789 & 0.725 \\ \hline
    Strength ($\beta_1$) & Coeff & 0.005 & 0.114 & 0.417 & 0.005 & 0.130 & 0.394 \\
          & SE    & 0.005 & 0.503 & 0.473 & 0.005 & 0.505 & 0.472 \\
          & $p$-value & 0.354 & 0.821 & 0.378 & 0.326 & 0.796 & 0.404 \\
          & Odds  & 1.005 & 1.121 & 1.518 & 1.005 & 1.139 & 1.483 \\ \hline
    Last goal ($\beta_2$) & Coeff & 6.360 & 6.359 & 8.387 & 3.537 & 3.465 & 4.201 \\
          & SE    & 4.160 & 4.161 & 4.518 & 2.396 & 2.401 & 2.670 \\
          & $p$-value & 0.126 & 0.126 & 0.063* & 0.140 & 0.149 & 0.116 \\
          & Odds  & 578.0 & 577.9 & 4391.7 & 34.38 & 31.97 & 66.74 \\ \hline
    Field ($\beta_3$) & Coeff & $-$0.162 & $-$0.161 & $-$0.180 & $-$0.165 & $-$0.164 & $-$0.182 \\
          & SE    & 0.129 & 0.129 & 0.140 & 0.129 & 0.129 & 0.140 \\
          & $p$-value & 0.208 & 0.212 & 0.200 & 0.198 & 0.203 & 0.193 \\
          & Odds  & 0.850 & 0.852 & 0.836 & 0.848 & 0.849 & 0.833 \\ \hline
    First ($\beta_4$) & Coeff & 0.125 & 0.123 & 0.141 & 0.126 & 0.123 & 0.134 \\
          & SE    & 0.121 & 0.121 & 0.133 & 0.121 & 0.121 & 0.133 \\
          & $p$-value & 0.301 & 0.309 & 0.288 & 0.297 & 0.306 & 0.313 \\
          & Odds  & 1.133 & 1.130 & 1.152 & 1.134 & 1.131 & 1.144 \\ \hline
    Goal diff ($\beta_5$) & Coeff & 0.046 & 0.036 & $-$0.010 & 0.029 & 0.020 & $-$0.022 \\
          & SE    & 0.135 & 0.135 & 0.146 & 0.139 & 0.139 & 0.151 \\
          & $p$-value & 0.736 & 0.788 & 0.946 & 0.836 & 0.883 & 0.882 \\
          & Odds  & 1.047 & 1.037 & 0.990 & 1.029 & 1.021 & 0.978 \\ \hline
    Observations &       & 292   & 292   & 246   & 292   & 292   & 246 \\
    AIC   &       & 408.5 & 409.4 & 345.5 & 408.2 & 409.0 & 344.5 \\ \bottomrule
    \end{tabularx}
\begin{tablenotes} \footnotesize
\item
\emph{Notes}:
The dependent variable is 1 (0) if the randomly chosen team A wins (loses) the penalty shootout. Each column represents a separate regression.
\item
Standard errors are in parentheses. Significance: * $p < 10\%$; ** $p < 5\%$; *** $p < 1\%$.
\item
Strength difference and last goal variables are defined in Section~\ref{Sec2}.
\end{tablenotes}
\end{threeparttable}
}
\end{table}

\begin{table}[t!]
  \centering
  \caption{Logistic regression models for winning \\ a penalty shootout, last goal variable $\mathit{LG}_5$}
  \label{Table_A2}
\centerline{
    \rowcolors{1}{}{gray!20}
\begin{threeparttable}
    \begin{tabularx}{0.75\textwidth}{ll RRR} \toprule \hiderowcolors
    Model &       & A7    & A8    & A9 \\
    Strength difference & & $\mathit{SD}_i^{(1)}$ & $\mathit{SD}_i^{(2)}$ & $\mathit{SD}_i^{(3)}$ \\
    Last goal variable & & \multicolumn{3}{c}{$\mathit{LG}_5$} \\ \bottomrule \showrowcolors
    Constant ($\beta_0$) & Coeff & $-$0.172 & $-$0.218 & $-$0.337 \\
          & SE    & 0.119 & 0.275 & 0.262 \\
          & $p$-value & 0.148 & 0.429 & 0.198 \\
          & Odds  & 0.842 & 0.804 & 0.714 \\ \hline
    Strength ($\beta_1$) & Coeff & 0.005 & 0.094 & 0.436 \\
          & SE    & 0.005 & 0.502 & 0.473 \\
          & $p$-value & 0.329 & 0.852 & 0.357 \\
          & Odds  & 1.005 & 1.098 & 1.546 \\ \hline
    Last goal ($\beta_2$) & Coeff & 0.214 & 0.208 & 0.262 \\
          & SE    & 0.149 & 0.149 & 0.162 \\
          & $p$-value & 0.151 & 0.162 & 0.106 \\
          & Odds  & 1.239 & 1.231 & 1.299 \\ \hline
    Field ($\beta_3$) & Coeff & $-$0.169 & $-$0.168 & $-$0.187 \\
          & SE    & 0.129 & 0.129 & 0.140 \\
          & $p$-value & 0.190 & 0.192 & 0.182 \\
          & Odds  & 0.845 & 0.846 & 0.830 \\ \hline
    First ($\beta_4$) & Coeff & 0.125 & 0.123 & 0.138 \\
          & SE    & 0.121 & 0.120 & 0.133 \\
          & $p$-value & 0.300 & 0.309 & 0.299 \\
          & Odds  & 1.133 & 1.131 & 1.148 \\ \hline
    Goal diff ($\beta_5$) & Coeff & 0.002 & $-$0.006 & $-$0.056 \\
          & SE    & 0.147 & 0.147 & 0.159 \\
          & $p$-value & 0.991 & 0.969 & 0.724 \\
          & Odds  & 1.002 & 0.994 & 0.945 \\ \hline
    Observations &       & 292   & 292   & 246 \\
    AIC   &       & 408.4 & 409.3 & 345.6 \\ \bottomrule
    \end{tabularx}
\begin{tablenotes} \footnotesize
\item
\emph{Notes}:
The dependent variable is 1 (0) if the randomly chosen team A wins (loses) the penalty shootout. Each column represents a separate regression.
\item
Standard errors are in parentheses. Significance: * $p < 10\%$; ** $p < 5\%$; *** $p < 1\%$.
\item
Strength difference and last goal variables are defined in Section~\ref{Sec2}.
\end{tablenotes}
\end{threeparttable}
}
\end{table}

\end{document}